\documentclass[%
 reprint,
 amsmath,amssymb,
 aps,
 pre,
]{revtex4-2}

\usepackage{graphicx}
\usepackage{dcolumn}
\usepackage{bm}
\usepackage{braket}
\usepackage{color}

\begin{document}

\preprint{APS/123-QED}

\title{The  Demon in the Doorway:  Quantum Nonergodicity of Connected Stadia}

\author{Akash D. Anandam}
\affiliation{
 Department of Physics, Harvard University, Cambridge, Massachusetts 02138, USA
}
\affiliation{Harvard College, Harvard University, Cambridge, Massachusetts 02138, USA}

\author{Eric J. Heller}
\affiliation{
 Department of Physics, Harvard University, Cambridge, Massachusetts 02138, USA
}

\affiliation{%
 Department of Chemistry and Chemical  Biology, Harvard University, Cambridge, Massachusetts 02138, USA
}%

\author{Roland Ketzmerick}
\affiliation{
 TU Dresden, Institute of Theoretical Physics and Center for Dynamics, 01062 Dresden, Germany
}%

\date{\today}

\begin{abstract}
We consider the eigenstates of two chaotic stadium shaped chambers, connected by a waveguide. The chambers may be arbitrarily large and the energy of the eigenstates arbitrarily high. If the connection between them is restricted to a finite number $n$ of modes, the system refuses to equilibrate. We find that the  population statistics of the eigenstates follows a rule discovered earlier in the case of quantum maps: an equipartition measure behaving as  $n/(1+n)$.  We find it remarkable that two essentially classical limit chambers can fail to equilibrate if they are connected by a quantum channel, playing a role of a quantum demon. The distribution of the population ratio of the chambers is surprisingly broad even for many connecting modes. It is well described by an appropriate random vector model. This means that a wavepacket launched in one chamber will ``remember'' its birth chamber forever, connecting to a broader notion of Quantum Birthplaces.

\end{abstract}

\maketitle

\section{Introduction}

Understanding conditions under which quantum systems exhibit deviations from ergodicity is an ongoing subject of research in quantum chaos. Classically, one expects a uniform exploration of all phase space after a sufficient period of time; quantum mechanically there are systematic deviations from such ergodicity. Paradigmatic examples of such include the phenomenon of quantum scars \cite{Heller1984}, bouncing-ball states in stadium billiards \cite{BunimovichBouncingBall,TomsovicHeller1993}. Such phenomena illustrate different pathways for  quantum mechanics to violate ergodicity in classically chaotic systems, which is relevant to thermalization.

Counting quantum states, rather than measuring classical phase-space
volume, is the \textit{modus operandi} of quantum statistical mechanics.
The eigenstates can differ markedly from classical expectations, yet this
is no threat to the ensemble, which accepts whatever they are and counts
them. Nothing requires the ensemble to fill the classical energy shell,
much less individual eigenstates.

It is no surprise that smaller systems and low temperatures are fertile territory for quantum effects which may skew a classically chaotic system farther from quantum ergodicity than one might expect. But surprises exist outside these safe bounds of small systems and low temperatures. They include scars at high energy in chaotic billiards\cite{Heller1984}, and many body scars at (nominally) infnite temperature\cite{Bernien2017, Turner2018, Ho2019,Serbyn2021}. Here we find such exceptions to quantum ergodicity, mediated by a kind of quantum demon at a constriction between two chaotic chambers. 

 Here we investigate   two classically ergodic stadium billiards connected by a neck carrying quantum mechanically 1-15 transverse modes. Transport is controlled by restricting phase-space flux. Work by MacKay, Meiss, and Percival as well as analysis by Meiss demonstrated classically that partial barriers can have suppressed transport even in very chaotic systems \cite{MacKayMeissPercival1984,Meiss2015}. Quantum mechanically it has been established that eigenstates and wavepackets of such systems may localize to particular regions of the chaotic system \cite{Brown1986, Geisel1986, MacKay1988, BohigasTomsovicUllmo1993, Maitra2000, Gronqvist2005, Shim2011}.

An earlier study abstracted the essence of this problem using quantum maps, with chaotic regions separated by a partial transport barrier. Michler et al.\ found that the equipartition measure of eigenstates in such systems follows a universal curve as a function of the coupling parameter $\Phi/h$, where $\Phi$ is the classical flux transported by a turnstile across the partial barrier and $h$ is the size of a Planck cell \cite{Backer2012PRL}. Using a random-matrix model they demonstrated that the equipartition measure $\braket{w_{12}}$, see Eq.~(\ref{Eq:equipartition_definition}), transitions smoothly from localized to quantum ergodic regimes, following a curve of the form $x/(1+x)$, where $x=\Phi/h$ is the number of modes carried by the turnstile. 

Thus far the transition curve has been established for idealized settings such as minimal random matrix models and discrete-time maps with phase-space turnstiles \cite{Backer2012PRL}. It is an open question whether such a curve holds for continuous physical quantum systems. Stadium billiards provide the natural choice to test the curve, as they are standard paradigms of classical chaos first investigated by Sinai and Bunimovich \cite{Sinai1970} \cite{Bunimovich1979}. 

In this paper, we examine quantum ergodicity deviations in systems of two stadium billiards connected  by a small channel. In our system, the coupling is governed by a finite number of transverse modes supported by the thin channel. By computing large datasets of eigenstates with Dirichlet boundary conditions over varying channel widths, we measure the population disparity between the two chambers. This is quantified by the equipartition measure $\braket{w_{12}}{}$ established by \cite{Backer2012PRL}. We find that as a function of the number of transverse modes it follows the same curve previously derived in random matrix models with local coupling. This demonstrates the universality of the transition from non-ergodic to quantum ergodic eigenstates. 

Beyond the average equipartition measure, we analyze fluctuations in the imbalance of eigenstates. This is quantified by the ratio of the quantum probability weight in one billiard for each eigenstate to its classically expected value from ergodicity. We find that the distribution of this ratio is surprisingly broad, even for as many as 15 transverse modes in the channel. We find quantitative agreement with a  random vector model without any fitting parameter. This was remarkable because apparently peculiarities of the stadium, such as scars and bouncing ball modes, are not able to significantly skew the statistics.

Finally, our analysis connects these localization results for eigenstates to a broader notion of Quantum Birthplaces, introduced in Ref.~\cite{Graf2026Birthmarks}, in which quantum states remain enhanced in the regions in which they were originally launched. 

The connected stadium billiard provides a laboratory to investigate controlled transport in real-space systems. By analyzing the equipartition measure and the dependence of regional probability deviations on the number of transverse modes, we infer the conditions under which ergodicity does and does not emerge. This work establishes a bridge between phase-space analysis of ergodicity violations and physically realizable quantum systems, and it indicates that the role of quantum memory may play a larger role in dynamics of such systems than previously discussed.

\section{Eigenstates of connected stadia}

\begin{figure}
    \includegraphics[scale=0.85]{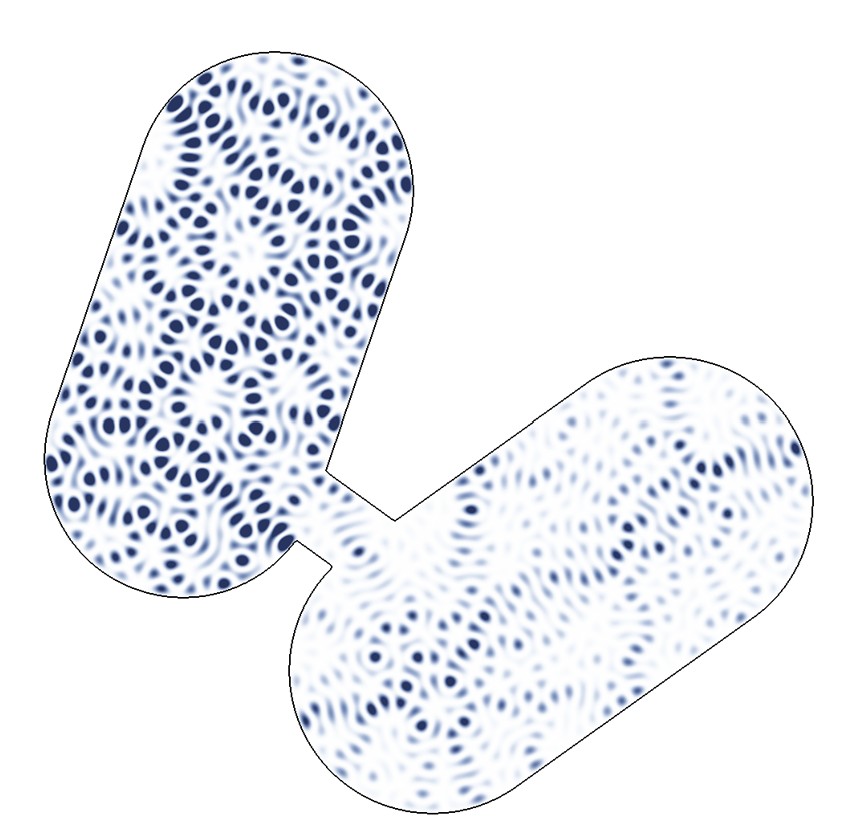}
    
\caption{\label{fig:final_potential} Two connected chaotic stadium billiards of similar but unequal sizes with the intensity distribution of an exemplary eigenstate. A strong imbalance of the total intensity in each part can be observed.
This deviation from quantum ergodicity occurs even though the underlying classical dynamics is ergodic and the connecting channel supports 6 modes at this energy.}
\end{figure}

We study two stadium billiards of similar but unequal sizes connected by a channel at some angle avoiding unwanted symmetries, see Fig.~\ref{fig:final_potential}. We tested variants in which the channel had different widths, made different angles with the billiards, was in different locations, and also analyzed a system in which a constriction is introduced in the channel.
The classical dynamics for the stadium billiard has been proven to be ergodic~\cite{Bunimovich1979}.
Here we assume that this continues to hold for two connected stadium billiards.

The eigenstates $\psi_n$ are governed by the time-independent Schrödinger equation
\begin{equation}
    -\nabla^2 \psi_n = E_n \psi_n,
\end{equation}
with Dirichlet condition $\psi_n=0$ at the boundary. Here we use units such that $\hbar^2/2m=1$ and the wavenumber $k_n=\sqrt{E_n}$.

For numerical computations, we represent the geometry on a 1024x1024 Cartesian grid. We have also inspected higher energy eigenstates on 2048x2048 and 4096x4096 grids, and we saw the same trends, with $n$, without the thorough statistical analysis given here.   A black-and-white image specifies the accessible and excluded regions and is converted into a binary mask. A discrete signed-distance field is then constructed using Euclidean distance transforms, with positive values inside the accessible region and negative values outside \cite{Sethian1999,Virtanen2020SciPy}. 
The Hamiltonian is discretized using a five-point finite-difference stencil, retaining unknowns only at interior grid points. Dirichlet conditions are imposed through a symmetric ghost-value construction that enforces a vanishing wavefunction at the interpolated boundary \cite{Gibou2002JCP}. For the distance field constructed from our binary mask, boundary crossings lie halfway between adjacent interior and exterior grid points. This produces a real symmetric sparse matrix. Eigenstates are computed using ARPACK's implicitly restarted Lanczos method through SciPy, with shift-invert spectral transform and sparse LU factorization \cite{Virtanen2020SciPy,Lehoucq1998ARPACK}. A computational step targets 256 eigenstates near a selected energy. Multiple shifts sample the desired energy interval. Repeated states are removed using both energy agreement and wavefunction overlap.

\begin{figure*}[t]
    \includegraphics[width=\textwidth]{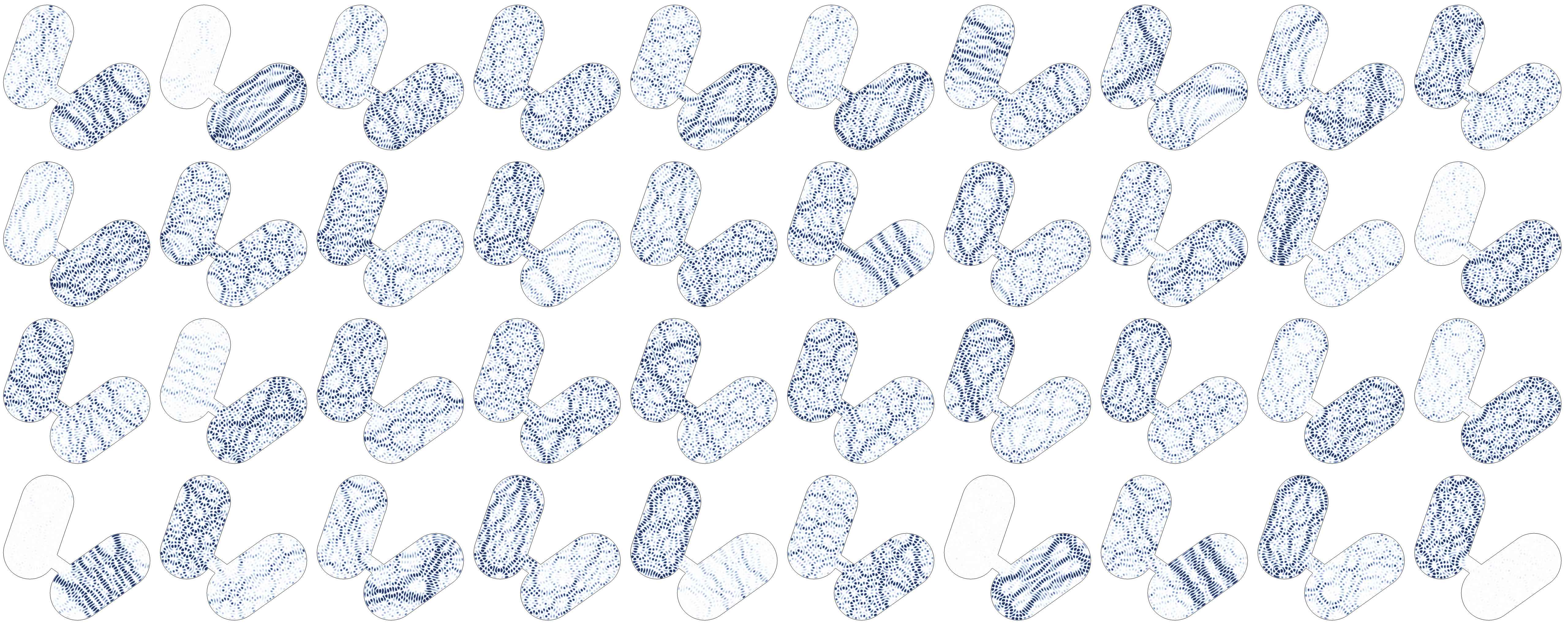}
    \includegraphics[width=\textwidth]{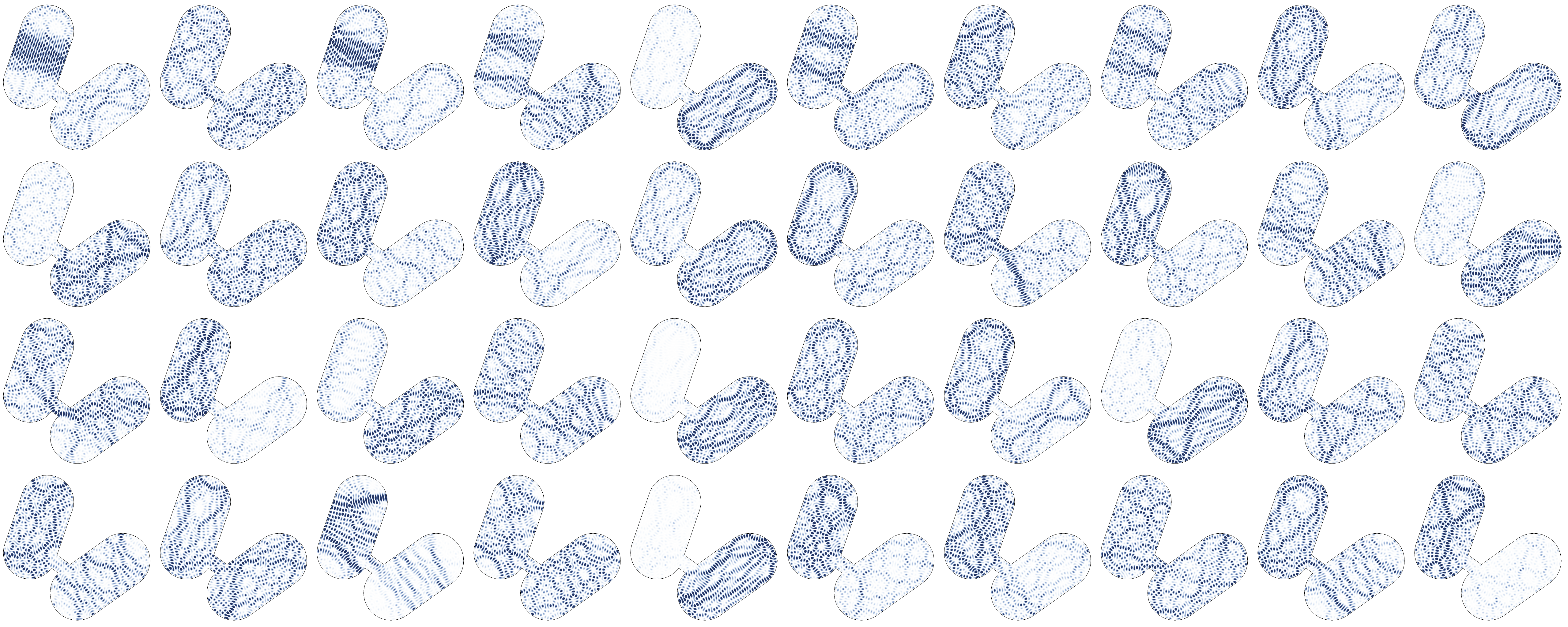}
    \caption{\label{fig:montage} Consecutive eigenstates with $n=6$ transverse modes in the channel, showing various degrees of imbalance.}
\end{figure*}

The intensity distribution $|\psi_n(x,y)|^2$ of a sample eigenstate is depicted in Fig.~\ref{fig:final_potential}
at an energy, where the connecting channel supports 6 transverse modes.
Clearly, the intensity is strongly imbalanced, even though the underlying classical system is ergodic.
Figure \ref{fig:montage} displays 80 consecutive eigenstates at the same energy range.
This visually demonstrates that there is a substantial imbalance in many of the eigenstates.
Peculiarities of the stadium, such as scars and bouncing ball modes, can be observed in many of these eigenstates. 
By comparison with a random vector model we will find below that they play no significant role in the statistical analysis of the imbalance.

\subsection{Quantifying Deviations from Quantum Ergodicity}

We partition the system in Fig.~\ref{fig:final_potential} into regions $\Gamma_1$ and $\Gamma_2$, 
each consisting of one part of the system and half of the channel.
The relative areas are denoted by $c_1$ and $c_2$ with $c_1 + c_2 = 1$.
Specifically, we have $c_1 = 0.524$, which is sufficiently different from $c_1=0.5$,
such that there are no degeneracies of eigenstates of the uncoupled parts of the system. 

For the $m$-th eigenstate $\psi_m$ we define the quantum weights $q_1^{(m)}$ and $q_2^{(m)}$ in each region by
\begin{equation}
\label{Eq:definition_quantum_weight}
    q_i^{(m)} = \int_{\Gamma_i} |\psi_m(\boldsymbol{r})|^2 \, \text{d}A \, ,
\end{equation}
where $q_1^{(m)} + q_2^{(m)} = 1$ for normalized eigenstates.
Quantum ergodicity in the semiclassical limit, i.e., large energy or small wavelength, corresponds to $q_i^{(m)}=c_i$~\cite{Shnirelman_Uspekhi.Mat.Nauk_29_181_1974, Colindeverdiere_comm.math.phys_102_497_1985, zelditch_duke.math.j_55_919_1987}.

Deviations from quantum ergodicity of the $m$-th eigenstate can be quantified in multiple ways. 
We will use (i)~the \textit{ratio} of the quantum weight $q_i$ to the relative area $c_i$ in each region $\Gamma_i$,
\begin{equation}
    r_i^{(m)} = \frac{q_i^{(m)}}{c_i} 
    \, ,
    \label{Eq:ratio_definition}
\end{equation}
which lies in the interval $[0, 1/c_i]$ and is one in the quantum ergodic case.
Additionally, we use
(ii)~the \textit{equipartition measure}~\cite{Backer2012PRL}
\begin{equation}
    w_{12}^{(m)} = \frac{q_1^{(m)}}{c_1} \ \frac{q_2^{(m)}}{c_2} 
    = r_1^{(m)} r_2^{(m)}
    \, ,
    \label{Eq:equipartition_definition}
\end{equation}
which is the product of the ratios in both regions.
The equipartition measure vanishes for states that completely localize in any of the two regions
and is one in the quantum ergodic case.
It lies in the interval $[0, 1/(4 c_1 c_2)]$.

We are interested in the statistical properties of both measures for eigenstates from energy intervals,
which are sufficiently small to have comparable properties and at the same time sufficiently large to have many eigenstates. 
Specific energy intervals will be defined below.

Two results follow immediately.
Averaging the ratio $r_i$ over the eigenstates of a sufficiently large energy interval
one expects according to the stacking theorem~\cite{lu_antiscarring_2025}
\begin{equation}
    \langle r_i \rangle    = 1
    \, ,
    \label{Eq:ratio_mean}
\end{equation}
namely the averaged intensity of consecutive eigenstates converges to the classical expectation value.
Furthermore, it can be shown from the above definitions
that the variance of the ratio $r_i$ is related to the average of 
the equipartition measure $w_{12}$ by
\begin{equation}
    \text{Var}(r_i) 
    = \langle (r_i - \langle r_i \rangle)^2 \rangle
    = \frac{1-c_i}{c_i} \big( 1 - \langle w_{12} \rangle \big) 
    \, .
    \label{Eq:ratio_variance_relation_equipartition}
\end{equation}
Here we use Eq.~(\ref{Eq:ratio_mean}) and the brackets $\langle \dots \rangle$ stand for averaging
over the eigenstates of an energy interval.

\subsection{Effective Coupling Parameter}

The coupling of the two billiards is controlled by the width $W$ of the channel that connects them.
Depending on the energy $E$ and the corresponding wavelength $\lambda = \frac{2\pi}{k} = \frac{2\pi}{\sqrt{E}}$
one can define the integer number of available transverse modes
\begin{equation}
     n = \lfloor \frac{W}{\lambda / 2} \rfloor
     \, .
    \label{Eq:number_definition}
\end{equation}
We will use this number $n$ of transverse modes
as the effective coupling parameter between regions $\Gamma_1$ and~$\Gamma_2$. 

We define the energy intervals
\begin{equation}
     I_n = \left[ \frac{\pi^2 n^2}{W^2}, \frac{\pi^2 (n+1)^2}{W^2} \right]
     \, ,
\end{equation}
in which all eigenstates have the same number~$n$ of transverse modes in the channel.
We find no relevant dependence of the eigenstate imbalance within such an interval. This is expected, since the length of the channel
is several wavelengths long, and thus the evanescent contributions are sufficiently small.
The eigenstates of the energy interval $I_{n=0}$, where one has coupling by evanescent modes only, are not considered here.

We also checked that the ratio $r_i$ averaged over the eigenstates of an interval $I_n$ follows the classical expectation value, Eq.~(\ref{Eq:ratio_mean}),
within statistical uncertainty. 
This follows from the stacking theorem~\cite{lu_antiscarring_2025},
as the width of an energy interval $I_n$ is 
\begin{equation}
     \Delta E = \frac{\pi^2}{W^2} (2n + 1)
     \, ,
\end{equation}
corresponding to a time $\Delta t = 1/ \Delta E$ during which a particle
with velocity $\sqrt{E} = \frac{\pi}{W} (n+1)$ travels a distance
$\sqrt{E} \Delta t = \frac{W(n+1)}{\pi(2n+1)} < W$, which is smaller than the smallest distance~$W$
in the billiard.

One can show that the number $n$ of transverse modes in the channel is identical to the dimensionless coupling parameter $\frac{\Phi}{h}$ used to describe quantum transport across partial barriers in two-dimensional quantum maps used in Ref.~\cite{Backer2012PRL}.
There $\Phi$ is the flux of a turnstile, which crosses a partial barrier in two-dimensional phase space and $h$ is Plancks constant.
For our  billiard system phase space has four dimensions and thus a section of the channel of width $W$
is crossed by the four-dimensional phase-space volume
\begin{equation}
    \Phi_{4\text{D}} = W \int_{-\frac{\pi}{2}}^{\frac{\pi}{2}} \text{d}\varphi \ \delta s \ \cos \varphi \ p \ \delta p
        = 2 W \ \delta t \ \frac{p^2}{m} \ \delta p  
     \, ,
\end{equation}
per time interval $\delta t$ at momentum $p$ (such that $\delta s = \frac{p}{m} \delta t$) and for a small width in momentum $\delta p$
with the angular integral over the forward momentum directions.
This four-dimensional phase-space volume is related to the two-dimensional flux $\Phi$ used for quantum maps by
\begin{equation}
     \frac{\Phi}{h} = \frac{\Phi_{4\text{D}}}{h \ \delta E \ \delta t} 
     = 2 W \frac{p}{h} = \frac{W}{\lambda / 2} = n
     \, ,
\end{equation}
where we used $\delta E = \frac{p}{m} \delta p$ (from $E=\frac{p^2}{2m}$), $p=\hbar k = \frac{h}{\lambda}$,
and Eq.~(\ref{Eq:number_definition}).

\subsection{Equipartition measure}

An important measure is the averaged equipartition measure $\langle w_{12} \rangle$
as a function of the transverse mode number $n$.
The average is taken over eigenstates from the energy interval $I_n$.
Since for increasing $n$ the length of this interval increases and 
correspondingly the number of eigenstates increases, 
we determine just a sufficiently large subset of eigenstates in each interval
and consider their average.

\begin{figure}
\includegraphics[scale=0.45]{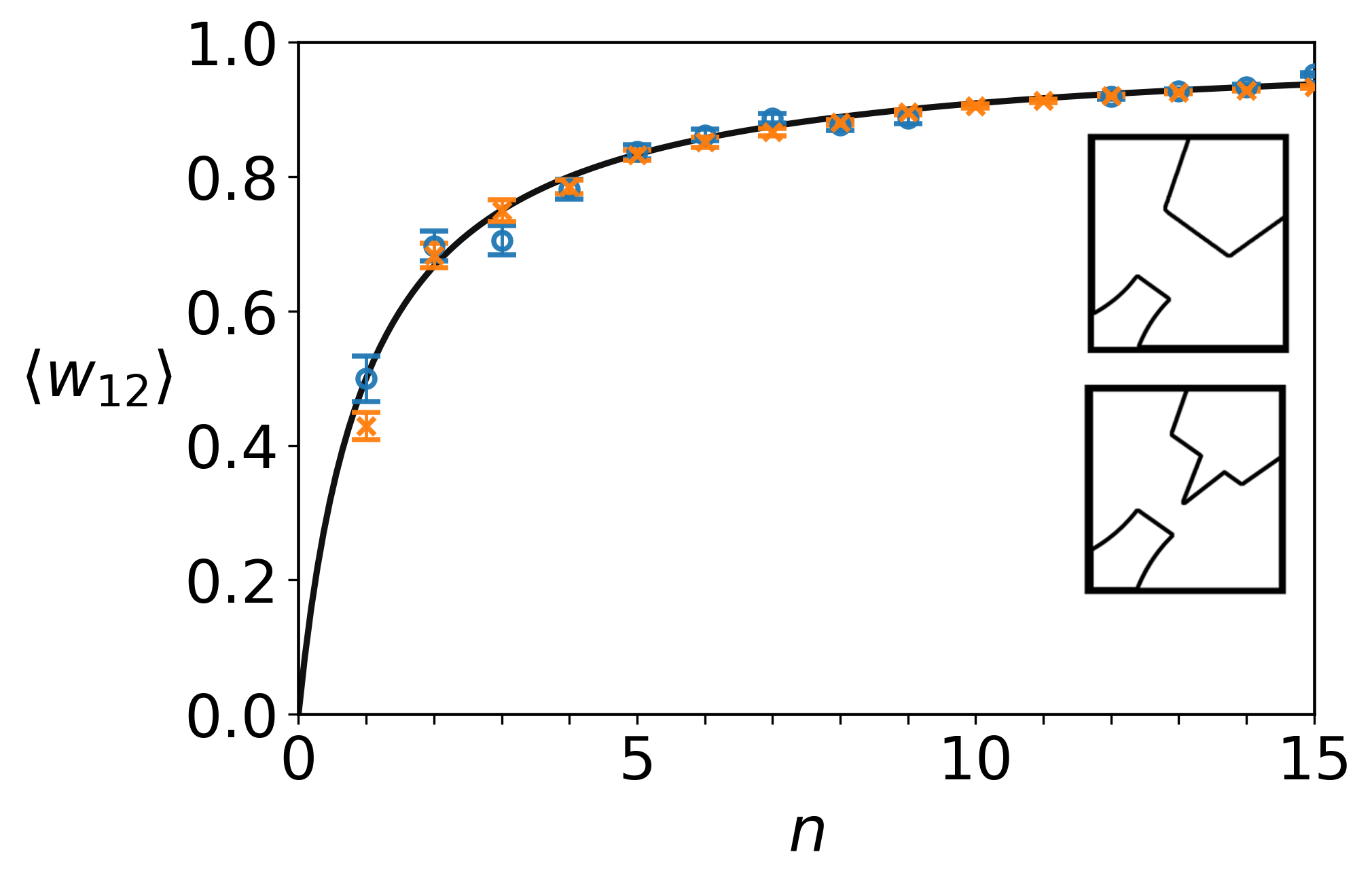}
    \caption{\label{fig:transition_curve} Average equipartition measure $\braket{w_{12}}$ vs the number $n$ of transverse modes at the narrowest point of the channel. Error bars of $\braket{w_{12}}$ are presented for the straight channel (blue) and constricted channel (orange) compared to universal transition curve (black),
    Eq.(\ref{Eq:transition_curve}). The insets depict the straight channel (upper) and the constricted channel (lower).
}
\end{figure}

In Fig.~\ref{fig:transition_curve} the averaged equipartition measure $\langle w_{12} \rangle$
is shown for $1 \le n \le 15$. 
This is done for the geometry of Fig.~\ref{fig:final_potential} with a straight channel
(see upper inset) as well as for a channel with an additional constriction 
(see lower inset). 
For the constricted channel $W$ is the width at the narrowest point of the channel
and about a factor of 2.6 smaller than for the straight channel. 
Thus here the number $n$ of transverse modes refers to the width at the constriction
and the eigenstates used in Fig.~\ref{fig:transition_curve} are at 
correspondingly higher energies than for the straight channel.

In both cases the averaged equipartition measure
follows the universal transition curve
\begin{equation}\label{Eq:transition_curve}
    \braket{w_{12}} = \frac{n}{1+n}, 
\end{equation}
which was derived in Ref.~\cite{Backer2012PRL} from a phenomenological 
2 by 2 matrix model for continuous $n = \frac{\Phi}{h}$ 
and is also the result of a random vector model for integer $n$,
see Eq.~(\ref{Eq:rv_w12}).
This extends the observations from quantum maps~\cite{Backer2012PRL} to the realm of quantum billiards,
where the eigenstates have a clear interpretation in position space and 
are experimentally accessible.
The key parameter describing the coupling is the number $n$ of transverse modes in the channel.
The fact that introducing a constriction in the channel does not change the relation between the equipartition measure and effective coupling underscores the universality of the transition curve. We note the agreement despite the fact that the eigenstates exhibit bouncing ball modes and periodic orbit scars, as observed in Figure \ref{fig:montage}.  This was a little surprising, since chambers with rougher walls exist which could virtually eliminate these localization features

\begin{figure}
\includegraphics[scale=0.45]{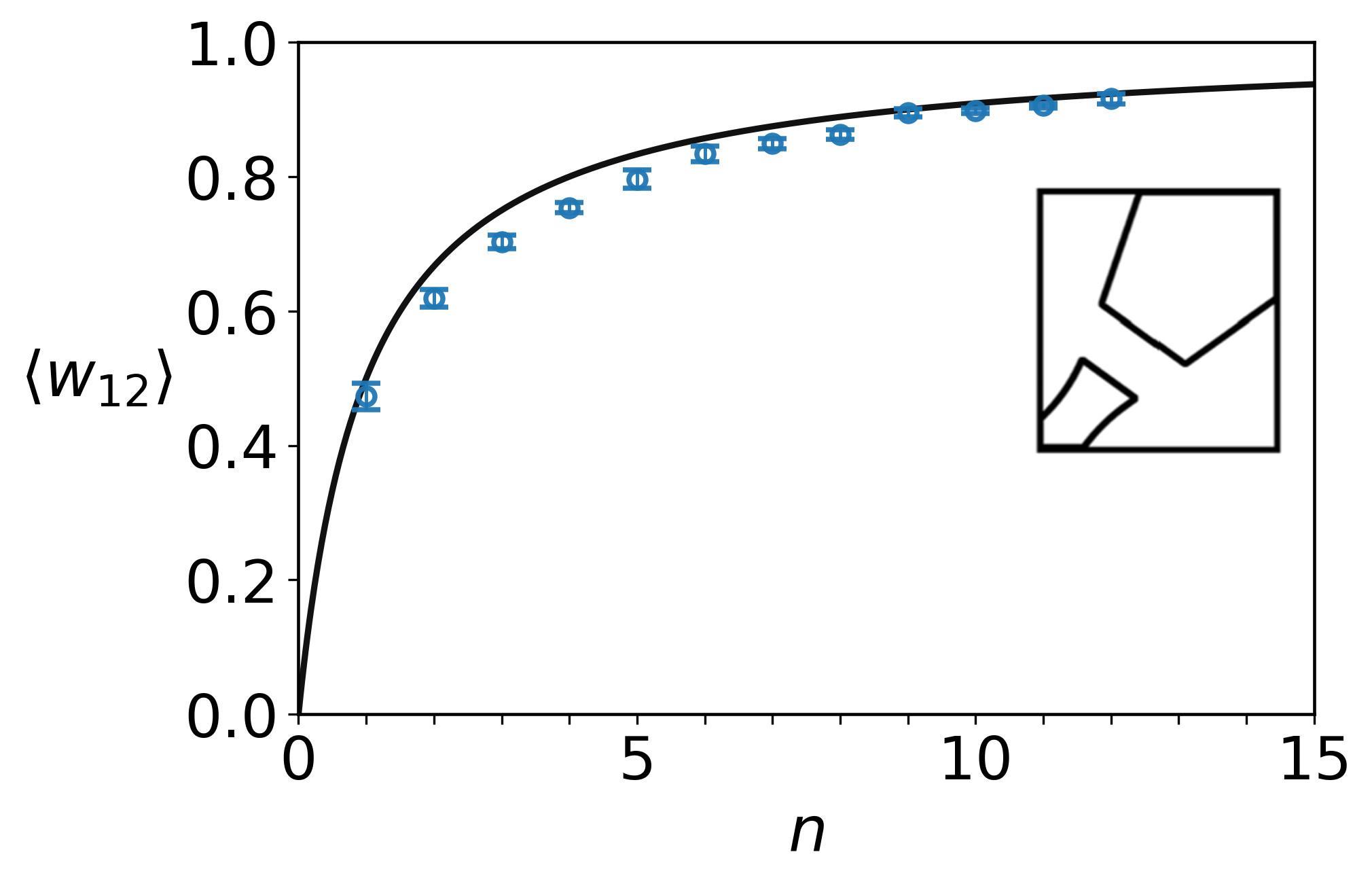}
\caption{\label{fig:thinner_deviation} Same as Fig.~\ref{fig:transition_curve} for thinner channel.}
\end{figure}

We studied various variations of the geometry of Fig.~\ref{fig:final_potential},
e.g., varying the location, angle, and width of the channel.
We found similar agreement as in Fig.~\ref{fig:transition_curve}. 
There is one exception for a thinner channel, see Fig.~\ref{fig:thinner_deviation},
where we observe some small but systematic deviations from the transition curve
in the range $2 \le n \le 7$ towards even stronger imbalance.
We have not found an explanation for this small deviation in this specific geometry, 
but for completeness give the following details: The width of the channel is resolved by 55 pixels
(compared to 96 pixel for the geometry of Fig.~\ref{fig:final_potential}).
We studied in particular the case, $n=5$, and found that neither rounding the edges of the channel, generating a complete set of eigenstates in the window, or increasing the grid resolution from 1024$\times$1024 to 2048$\times$2048 made the equipartition measure align better with the universal transition curve.

\subsection{Imbalance of eigenstates}
We analyze the macroscopic imbalance of individual eigenstates, 
as prominently visualized in Fig.~\ref{fig:montage}. 
Specifically, we choose region $\Gamma_1$ (one could just as well choose $\Gamma_2$)
and study the ratio $r_1$, defined in Eq.~(\ref{Eq:ratio_definition}).
It is the ratio of the quantum weight $q_1$ in the region $\Gamma_1$ 
to the fraction $c_1$ of the area of this region.
Recall that the ratio $r_1$ is one in the quantum ergodic case,
ranges in the interval $r_1 \in [0, \frac{1}{c_1}]$,
and averages to one for eigenstates with the same number $n$ of transverse modes.

\begin{figure}
    \centering
    \includegraphics[scale=0.4]{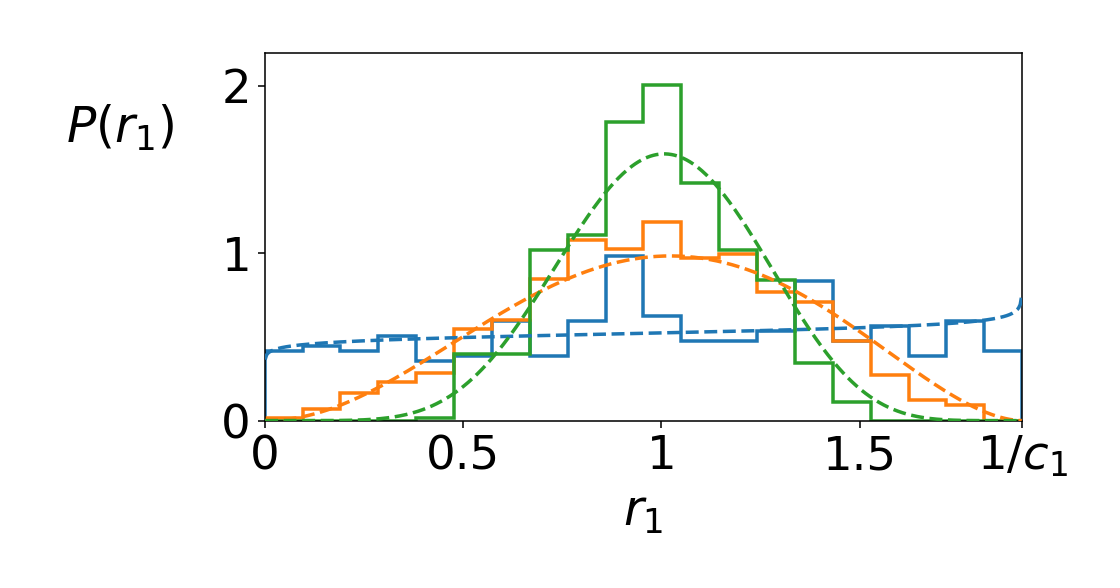}
    \caption{\label{fig:ratio_hist_no_obstacle} 
    Histogram of the ratio $r_1=q_1/c_1$ of eigenstates for the geometry of Fig.~\ref{fig:final_potential} ($c_1=0.524$) and number of modes $n=2$ (blue), $n=6$ (orange), $n=15$ (green)
    compared to probability densities $P_{n,c_1}(r_1)$, Eq.~(\ref{Eq:rv_distribution_ratio}) 
    for a random vector model (dashed lines).
    }
\end{figure}

Figure~\ref{fig:ratio_hist_no_obstacle} shows a histogram of ratios $r_1$ for eigenstates 
with number of transverse modes $n=2$, $6$, and $15$. 
As the number of modes increases, the distribution changes from uniform to more and more
concentrated around the mean $r_1=1$.
But even for $n=15$ modes in the channel, the distribution is quite broad.
For $n=6$ modes it extends to the ends with the extreme cases of almost all weight
in one of the stadium billiards, as can be seen in the sequence of eigenstates shown in Fig.~\ref{fig:montage}.

This persistence strenthens the notion of a quantum demon at the constriction, not a Maxwell's demon, but just as effective at preventing equlibrium. The quantum demon requires no apologies; it really exists. 

These numerical findings for connected stadium billiards agree very well with
the probability densities $P_{n,c_1}(r_1)$, Eq.~(\ref{Eq:rv_distribution_ratio}),
derived for a random vector model below.

\begin{figure}
    \includegraphics[scale=0.4]{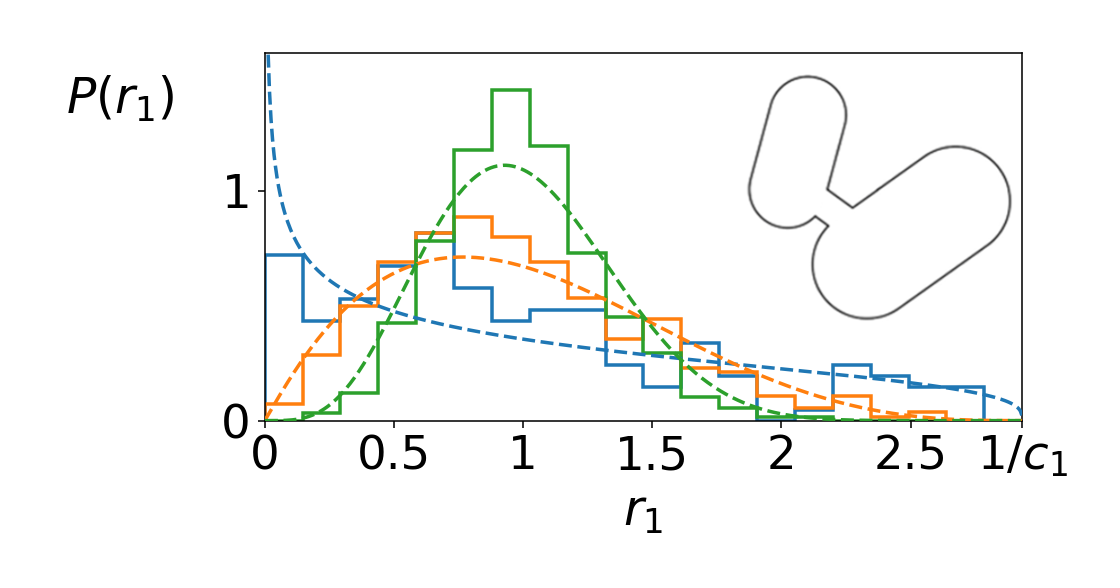}
    \caption{\label{fig:ratio_uneven} 
    Same as Fig.~\ref{fig:ratio_hist_no_obstacle} for connected stadium billiards of different size ($c_1=0.34$)
    shown in the inset.
    }
\end{figure}

The case of quite different sizes of the two stadium billiards with $c_1 = 0.34$
is shown in Fig.~\ref{fig:ratio_uneven}.
We find qualitatively similar results, but with asymmetric distributions extending far beyond $r_1=1$.
Still the average is at $r_1=1$.
The probability densities $P_{n,c_1}(r_1)$, Eq.~(\ref{Eq:rv_distribution_ratio}),
from the random vector model again very well describe the numerical findings.

\begin{figure}
    \includegraphics[scale=0.44]{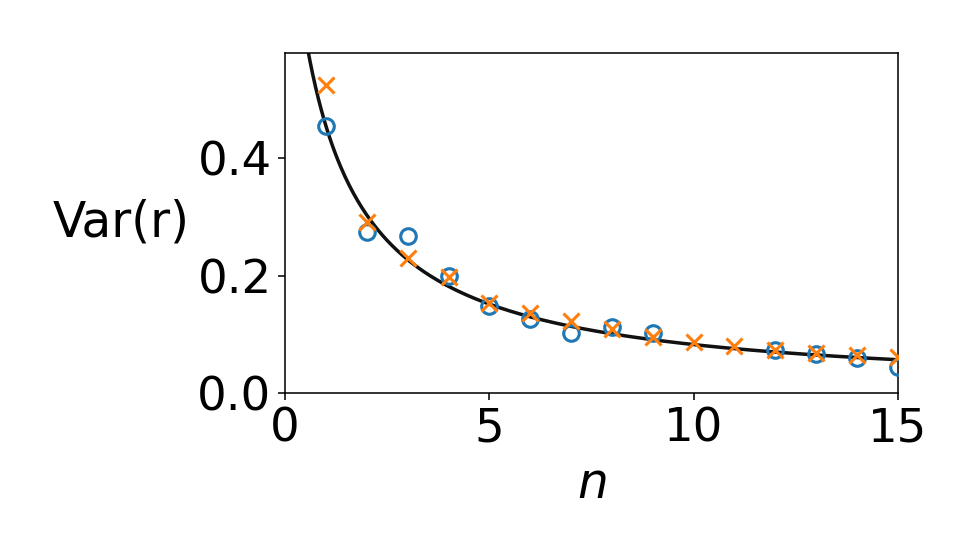}
    \caption{\label{fig:variance_no_obstacle_numerical_rmt} 
    Variance $\text{Var}(r_1)$ vs $n$ for straight channel (blue circles) and constricted channel (orange crosses),
    compared to Eq.~(\ref{Eq:ratio_variance}) (black line).
    }
\end{figure}

Finally, we determine the variance $\text{Var}(r_1)$ of the ratios $r_1$, depending on the number $n$ of modes.
From Eq.~(\ref{Eq:ratio_variance_relation_equipartition}) and the universal
transition curve Eq.~(\ref{Eq:transition_curve}) for the equipartition measure, we find
\begin{equation}
    \text{Var}(r_i) 
    = \frac{1-c_i}{c_i} \frac{1}{1+n} 
    \, ,
    \label{Eq:ratio_variance}
\end{equation}
which is supported by the random vector model, Eq.~(\ref{Eq:rv_ratio_variance}).
The variance of the eigenstate ratios for the geometry of Fig.~\ref{fig:final_potential}
with $c_1 = 0.524$ for straight and constricted channel follow
this prediction, see Fig.~\ref{fig:variance_no_obstacle_numerical_rmt}.

\subsection{Random Vector Model}

Random vector models have been used to describe the properties of eigenfunctions in chaotic quantum systems
\cite{Brody1981, Nonnenmacher1998, Backer2003}.
We give a random vector model of the statistics of 
eigenstates in connected chaotic billiards.
We represent an eigenfunction of the coupled system
by a random vector of length~$N$, for time-reversal symmetric systems,
where the eigenfunctions are real. 
The case of broken time-reversal could be analyzed similarly
with complex random variables.

In the uncoupled case the random vector consists of
two indepedent random vectors representing the two regions $\Gamma_1$ and $\Gamma_2$ of the system.
Each vector consists of $N_i = c_i N$ independent real random variables $\phi_j$ 
with $j=1,\dots,N_1$ for region~$\Gamma_1$,
$j=N_1+1,\dots,N$ for region~$\Gamma_2$,
and $N_1+N_2=N$.
They are individually normalized by 
\begin{equation}
    \label{Eq:rv_normalization}
    \sum_{j=1}^{N_1} | \phi_j |^2 = q_1
    \quad \text{and} \quad
    \sum_{j=N_1 + 1}^{N} | \phi_j |^2 = q_2
    \, ,
\end{equation}
where the quantum weights $q_1, q_2 \in [0,1]$ 
can be chosen freely as long as $q_1 + q_2 =1$ holds.
In the limit $N \to \infty$ it is known that the distribution at an individual
site of region $\Gamma_i$ approaches a Gaussian with mean zero and variance $v_i = q_i/N_i$.
By construction these variances are related by 
\begin{equation}
    \label{Eq:rv_variance_relation}
    c_1 v_1 + c_2 v_2 = \frac{1}{N}
    \, .
\end{equation}
The case of a quantum ergodic eigenfunction (no imbalance) is described by $v_1=v_2=1/N$.

A channel with $n$ modes between connected billiards
corresponds in the random vector model 
to $n$ specific sites in region $\Gamma_1$ (say $j=1,\dots, n$)
being coupled to $n$ specific sites in region $\Gamma_2$ (say $j=N_1 + 1,\dots,N_1 + n$)
with $n \ll N_1, N_2$.
We now require that the summed weight of these $n$ sites 
is equal on each side of the channel,
\begin{equation}
    \label{Eq:rv_condition}
    \sum_{j=1}^{n} | \phi_j |^2 = \sum_{j=N_1}^{N_1 + n} | \phi_j |^2
    \, .
\end{equation}
This assumes that in the channel there can be some unspecified unitary coupling, but no change in total weight.
Quite importantly, this coupling condition does not affect the normalization
in each region, Eq.(\ref{Eq:rv_normalization}),
as we have $n \ll N_1, N_2$ and $N \to \infty$. 
The aim of this random vector model is to find the probability distribution for pairs
$q_1, q_2$ or equivalently for variances $v_1, v_2$ under the condition of
equal weights at the channel, Eq.~(\ref{Eq:rv_condition}).

Intuitively, one expects that for variances $v_1 \approx v_2$ 
it should be easier to fulfill equal weights at the channel, Eq.~(\ref{Eq:rv_condition}),
compared to the case when $v_1$ is very different from $v_2$.
Note however that this intuition turns out to be wrong for 
the special case $n=1$, see below.
For increasing $n$ the summed weight at the channel becomes more narrowly distributed around $n v_i$
on each side, such that equality requires $v_1$ to be closer to $v_2$. 

We now use that in the condition of equal weights at the channel, Eq.~(\ref{Eq:rv_condition}), 
each side is given by the sum $S_i$ of $n$ squared iid Gaussian random variables with variance $v_i$.
Thus $S_i$ follows a scaled chi-squared distribution with $n$ degrees of freedom,
\begin{equation}
    \chi^2_{n, v_i}(S_i) \propto \frac{S_i^{\frac{n}{2}-1}}{v_i^{\frac{n}{2}}} 
    \exp\left(-\frac{S_i}{2v_i}\right)
    \, ,
\end{equation}
where for the following considerations we ignore the normalization factor.
Note that $n=1$ corresponds to the Porter-Thomas distribution.

\subsubsection{Equal sizes $c_1=c_2$}
We start with the case of equally sized regions $c_1=c_2=\frac{1}{2}$,
which implies $v_1 + v_2 = \frac{2}{N}$.
The probability distribution $\tilde P_n(v_1, v_2)$ that the sums $S_1$ and $S_2$ are equal
is proportional to
\begin{align}
    &\tilde P_n(v_1, v_2) 
    \nonumber
    \\
    &\propto \int_0^\infty \text{d}S_1 \ \chi^2_{n, v_1}(S_1) \int_0^\infty \text{d}S_2 \ \chi^2_{n, v_2}(S_2) \ \delta(S_1 - S_2)
    \nonumber
    \\
    &\propto \int_0^\infty \text{d}S_1 \ \frac{S_1^{n-2}}{(v_1 v_2)^{\frac{n}{2}}} 
    \, \exp\left(-\frac{S_1}{N v_1 v_2}\right)
    \nonumber
    \\
    &\propto (v_1 v_2)^{\frac{n}{2}-1}
    \, ,
    \label{Eq:rv_distribution_P_v1_v2_equal}
\end{align}
where in the last step we ignore the constant integral $\int_0^\infty \text{d}x \, x^{n-2} \exp(-x)$
(and for $n=1$ one has to treat the lower end appropriately).

We now express the variances $v_1$ and $v_2$ by the ratio $r_1$ defined in
Eq.~(\ref{Eq:ratio_definition}) for region $\Gamma_1$, 
using the properties of the random vector model for $c_1=c_2$,
\begin{align}
    v_1 = \frac{r_1}{N}
    \quad \text{and} \quad 
    v_2 = \frac{2 - r_1}{N}
    \, .
\end{align}
This gives for the ratio $r_1 \in [0, 2]$ the probability density
\begin{equation}
    P_{n}(r_1) = \mathcal{N}_{n} \
    [r_1 (2 - r_1)]^{\frac{n}{2} - 1}
    \, ,
    \label{Eq:rv_distribution_ratio_equal}
\end{equation}
with normalization constant
\begin{equation}
    \mathcal{N}_{n} 
    = \frac{\Gamma \!\left(\frac{n+1}{2} \right)}{\sqrt{\pi} \ \Gamma \!\left( \frac{n}{2} \right)}
    \, .
\end{equation}
Note that for $n=1$ this distribution has narrow peaks at $r_1=0$ and $r_1=2$.

This result for the distribution $P_{n}(r_1)$ allows   determination of the mean and variance of the ratio $r_1$,
\begin{align}
    \langle r_1 \rangle &
    = \int_0^2 \text{d}r_1 \, r_1 P_{n}(r_1)
    = 1
    \\
    \text{Var}(r_1) &
    = \int_0^2 \text{d}r_1 \, (r_1-1)^2 P_{n}(r_1)
    =  \frac{1}{n+1}   
    \label{Eq:rv_ratio_variance_equal}
    \, .
\end{align}
For the equipartition measure using $r_2 = 2 - r_1$ it yields
\begin{equation}
\label{Eq:rv_w12_equal}
    \langle w_{12} \rangle 
    = \int_0^2 \text{d}r_1 \, r_1(2-r_1) P_{n}(r_1)
    = \frac{n}{n+1}   
    \, .
\end{equation}

\subsubsection{Unequal sizes $c_1 \ne c_2$}
For unequal sizes $c_1 \ne c_2$ the general relation between 
the variances, Eq.~(\ref{Eq:rv_variance_relation}), has to be used.
Starting from Eq.~(\ref{Eq:rv_distribution_P_v1_v2_equal}), however,
turns out to give distributions for $r_1$, which have a wrong mean value
$\langle r_1 \rangle \ne 1$. 
In other words the stacking theorem would not be fulfilled.
The origin is that the chi-squared distributions in
Eq.~(\ref{Eq:rv_distribution_P_v1_v2_equal}) do not consider the
unequal sizes of the two regions 
with different density of states
and therefore applies to the case $c_1=c_2$ only.

We find the following generalized approach to give reasonable results,
including $\langle r_1 \rangle = 1$.
It is based on the heuristic approach that
we take powers of both chi-squared distributions such that 
(i) the ratio of the exponents is given by the ratio $\frac{c_1}{c_2}$ of the size of the two regions,  
(ii) the sum of the two exponents remains 2, and 
(iii) they reduce to 1 for the case $c_1=c_2$.
For example for $c_1 > c_2$ effectively the distribution of $S_2$ is made narrower,
as it has to match more random vectors in $\Gamma_1$.

Then the probability distribution $\tilde P_n(v_1, v_2)$
for the case $c_1 \ne c_2$ is proportional to
\begin{align}
    &\tilde P_{n,c_1}(v_1, v_2) 
    \nonumber
    \\
    &\propto \int_0^\infty \text{d}S_1 \ \left[\chi^2_{n, v_1}(S_1)\right]^{2c_2} 
    \int_0^\infty \text{d}S_2 \ \left[\chi^2_{n, v_2}(S_2)\right]^{2c_1} \ \delta(S_1 - S_2)
    \nonumber
    \\
    &\propto \int_0^\infty \text{d}S_1 \ \frac{S_1^{n-2}}{v_1^{c_2 n} v_2^{c_1 n}} 
    \, \exp\left(-\frac{S_1}{N v_1 v_2}\right)
    \nonumber
    \\
    &\propto v_1^{c_1 n -1} v_2^{c_2 n -1}
    \, ,
    \label{Eq:rv_distribution_P_v1_v2}
\end{align}
We now express the variances $v_1$ and $v_2$ by the ratio $r_1$ defined in
Eq.~(\ref{Eq:ratio_definition}) for region $\Gamma_1$, 
using the properties of the random vector model,
\begin{align}
    v_1 = \frac{r_1}{N}
    \quad \text{and} \quad 
    v_2 = \frac{1 - c_1 r_1}{N(1-c_1)}
    \, .
\end{align}
This gives for the ratio $r_1 \in [0, 2]$ the probability density
\begin{equation}
    P_{n,c_1}(r_1) = \mathcal{N}_{n,c_1} \
    r_1^{c_1 n - 1} \left(\tfrac{1}{c_1} -  r_1 \right)^{(1-c_1) n - 1}
    \, ,
    \label{Eq:rv_distribution_ratio}
\end{equation}
with normalization constant
\begin{equation}
    \mathcal{N}_{n,c_1} 
    = \frac{c_1^{n-1} \ \Gamma(n)}{\Gamma (c_1 n) \Gamma ((1-c_1) n )}
    \, .
\end{equation}
This distribution $P_{n,c_1}(r_1)$ is used in Figs.~\ref{fig:ratio_hist_no_obstacle}
and~\ref{fig:ratio_uneven}.
We mention that for equal sized systems, $c_1=c_2=\tfrac{1}{2}$, the distribution reduces to 
Eq.~(\ref{Eq:rv_distribution_ratio_equal})
when using the Legendre duplication formula
$\Gamma(n) = \frac{2^{n-1}}{\sqrt{\pi}} \Gamma\!\left( \frac{n}{2} \right) \Gamma\!\left( \frac{n+1}{2} \right)$.

This result for the distribution $P_{n,c_1}(r_1)$ allows   determination of the  mean and variance of the ratio $r_1$,
\begin{align}
    \langle r_1 \rangle &
    = \int_0^{\tfrac{1}{c_1}} \text{d}r_1 \, r_1 P_{n,c_1}(r_1)
    = 1
    \\
    \text{Var}(r_1) &
    = \int_0^{\tfrac{1}{c_1}} \text{d}r_1 \, (r_1-1)^2 P_{n,c_1}(r_1)
    =  \frac{1-c_1}{c_1}\frac{1}{n+1}   
    \label{Eq:rv_ratio_variance}
    \, .
\end{align}
For the equipartition measure using $r_2 = \frac{1 - c_1 r_1}{1-c_1}$ it yields
\begin{equation}
\label{Eq:rv_w12}
    \langle w_{12} \rangle 
    = \int_0^{\tfrac{1}{c_1}} \text{d}r_1 \, r_1 \frac{1 - c_1 r_1}{1-c_1} P_{n,c_1}(r_1)
    = \frac{n}{n+1}   
    \, .
\end{equation}
Testing this result for billiards with strongly unequal sizes remains a future task.

\section{Quantum Birthplaces}

There are implications for wave packet transport due to the imbalance of the eigenstates. 
This has been studied for quantum maps with a partial barrier
by starting a wave packet on one side and observing the weight of the
wave packet on the other side at large times~\cite{Backer2012PRL}.
This so-called asymptotic transmitted weight, 
normalized by the classical weight given by ergodicity, 
shows the same universal transition as the equipartition measure $\langle w_{12} \rangle$,
Eq.(\ref{Eq:transition_curve}), with the number of modes $n$.
The same transition curve has been derived for the long-term dynamics in a 2 by 2 random matrix model describing coupled elastomechanical systems \cite{Gronqvist2005}.

The notion of Quantum Birthplaces, introduced in Ref.~\cite{Graf2026Birthmarks},
brings in a complementary perspective, addressing the question:  does quantum mechanics remember the room where the initial state was born? 
This is given by the long-time averaged probability density of a 
wave packet $\varphi(\boldsymbol{r}, t)$ given by
\begin{equation}
\label{Eq:time_average}
\begin{split}
    \bar P_\varphi(\boldsymbol{r})
    & = \lim_{T \rightarrow \infty} \frac{1}{T} \int_{T_0}^{T_0 + T} \text{d}t \ |\varphi(\boldsymbol{r}, t)|^2 
    \\
    & = \sum_m p_m \ |\psi_m(\boldsymbol{r})|^2
    \; ,
\end{split}
\end{equation}
which in the second line is expressed by the eigenstates $\psi_m(\boldsymbol{r})$
and the coefficients
\begin{equation}
    p_m = | \langle \varphi(t=0) | \psi_m \rangle |^2
    \; ,
\end{equation}
which describe the overlap of the initial wave packet with the eigenstate $\psi_m$.

Consider an arbitrary initial wave packet in one billiard, which we refer to as the birthplace.
A coefficient $p_m$ is greater, if the $m$-th eigenstate is stronger in the birthplace. Therefore such eigenstates, imbalanced towards the birthplace, 
have an enhanced contribution to the sum in Eq.(\ref{Eq:time_average}).
As a consequence the time-averaged wave packet $\bar P_\varphi(\mathbf{r})$ is
also stronger in the birthplace than expected from ergodicity.

Quantitatively, this can be described by defining time-averaged quantum weights
for an initial wave packet $\varphi$
in analogy to Eq.(\ref{Eq:definition_quantum_weight}) by
\begin{equation}
\label{Eq:definition_quantum_weight_averaged}
    \bar q_i = \int_{\Gamma_i} \bar P_\varphi(\boldsymbol{r}) \, \text{d}A \, .
\end{equation}
The corresponding time-averaged ratio for region $\Gamma_1$,
in the following assumed to be the birthplace, is
in analogy to Eq.(\ref{Eq:ratio_definition}) given by
\begin{equation}
\label{Eq:definition_ratio_averaged}
    \bar r_1 = \frac{\bar q_1}{c_1} =  \sum_m p_m \ \frac{q_1^{(m)}}{c_1}
    = \langle  r_1^2 \rangle
    \, ,
\end{equation}
where in the last step we assume that the initial wave packet
has an energy uncertainty of hundreds of eigenlevel spacings,
such that the sum can be replaced by the statistical average over
energy intervals as in our study of eigenstate properties.
Additionally, it is assumed that the coefficients $p_m$
factorize into three independent factors, namely the energy envelope
of the initial wave packet, an enhancement of the overlap by $r_1^{(m)}$,
and a universal fluctuating factor.

The second moment of the ratio $r_1$ on the right-hand side of 
Eq.(\ref{Eq:definition_ratio_averaged})
can now be expressed by the variance
$\text{Var}(r_1)$ and the equipartition measure $\langle w_{12} \rangle$
using Eq.(\ref{Eq:ratio_variance_relation_equipartition})
leading to
\begin{equation}
\label{Eq:ratio_averaged}
    \bar r_1 
    = \text{Var}(r_1) + 1
    = \frac{1}{c_1}(1 - c_2 \langle w_{12} \rangle)
    \, ,
\end{equation}
which for equal areas $c_1 = c_2 = \frac{1}{2}$ simplifies to
\begin{equation}
\label{Eq:ratio_averaged_equal_size}
    \bar r_1 
    = 2 - \langle w_{12} \rangle
    = 1+\frac{1}{n+1}
    \, .
\end{equation}
This quantitatively describes the birthplace enhancement of the wave packet after arbitrary long times.
Here, the dependence on the number $n$ of transverse modes in the channel connecting the two billiards
follows from the dependence found for the equipartition measure $\langle w_{12} \rangle$,
Eq.(\ref{Eq:transition_curve}).

For completeness, we mention that
the asymptotic transmitted weight studied for quantum maps \cite{Backer2012PRL} 
in the present notation corresponds to 
\begin{equation}
    \bar r_2 = \frac{\bar q_2}{c_2} =  \sum_m p_m \ \frac{q_2^{(m)}}{c_2}
    = \langle  r_1 r_2 \rangle = \langle w_{12} \rangle = \frac{n}{n+1}
    \, ,
\end{equation}
where we follow the same reasoning as in the paragraph after Eq.(\ref{Eq:definition_ratio_averaged})
and in the last two steps we use Eq.(\ref{Eq:equipartition_definition}) and Eq.(\ref{Eq:transition_curve}).

\section{Summary}

The eigenstates of two stadium billiards connected by an $n$-mode  channel are consistently uneven in the relative probability densities inside the two chambers.  The blame can be laid entirely on the channel, since the chambers on either side can be arbitrarily large or the energy arbitrarily high. It is as if a demon were at work in the channel, parsing flux unevenly, so that the population density in the two sides remains forever unequal.

By examining large datasets of eigenstates, we have determined average and distributions of the populations. Regardless of the  number of interior spatial modes, an elevated imbalance of eigenstate probability  persists, even  with many transverse modes in the channel. 

The key result is a universal transition curve for the population measure  depending only on the number of connecting modes. This also holds when one adds a constriction to the channel, and the modes are counted in the constricted region. 

A random vector model adequately  describes the distribution of eigenstate imbalances. It relates the number of transverse modes to both the equipartition measure and its variance. In the case of equal-sized regions, it yields a previously discovered  universal transition curve for the equipartition measure\cite{Backer2012PRL}. 

Finally, we connect the analysis of eigenstate statistics to the notion of Quantum Birthplaces, in which wavefunctions retain elevated probability densities in the region of a system they originally started in \cite{Graf2026Birthmarks}.

Our results extend phase-space theories of transport to physically realizable systems via a common transition curve from non-ergodic to  quantum ergodic regimes of eigenstates. The stadium billiard provides the physical foundation upon which to make such a connection. 

An interesting conclusion of this study is that the well known scars and bouncing ball modes in the stadium do not seem to have much effect on the statistics of population imbalance of the two sides. Even if the walls are modified to be more dispersive and diffractive, the same $n/(n+1)$ scaling holds. 

We hope to investigate connected random chains of such billiards which it seems must have eigenstates decaying exponentially away from a region of high density. It would also be interesting to study whether such a quantum demon would have an effect in few and many body systems.  

\section*{Acknowledgements}
We gratefully acknowledge important conversations with A.~Graf and J.~Keski-Rahkonen
as well as with B.~Dietz and T.~Guhr on the random vector model. R.K. was funded by the Deutsche Forschungsgemeinschaft (DFG, German Research Foundation) Grant No. 262765445.

\bibliography{bibliography}

\end{document}